\documentclass[11pt]{article}
\usepackage[IL2]{fontenc}
\usepackage[letterpaper,margin=1.00in]{geometry}
\usepackage{amsmath, amssymb, amsthm, amsfonts}
\usepackage{bbm}
\usepackage{amscd}
\usepackage{mathrsfs}

\usepackage{comment} 
\usepackage{ifthen}
\usepackage{tikz}
\usetikzlibrary{positioning,decorations.pathreplacing}
\usepackage{ bbold }
\usepackage{appendix}
\usepackage{graphicx}
\usepackage{color}
\usepackage{epstopdf}
\usepackage{wrapfig}
\usepackage{paralist}
\usepackage{wasysym}
\usepackage[textsize=tiny]{todonotes}

\usepackage{listings} 

\usepackage{pdflscape} 

\usepackage{framed}
\usepackage[framemethod=tikz]{mdframed}
\usepackage[bottom]{footmisc}
\usepackage{enumitem}
\setitemize{noitemsep,topsep=3pt,parsep=3pt,partopsep=3pt}
\usepackage[font=small]{caption}
\usepackage{xspace}

\usepackage{thmtools} 
\usepackage{thm-restate} 

\definecolor{darkgreen}{rgb}{0,0.5,0}
\definecolor{darkblue}{rgb}{0,0,0.6}
\usepackage{hyperref}
\hypersetup{
    unicode=false,          
    colorlinks=true,        
    linkcolor=darkblue,          
    citecolor=darkgreen,        
    filecolor=magenta,      
    urlcolor=cyan           
}

\newtheorem{theorem}{Theorem}[section]
\newtheorem{lemma}[theorem]{Lemma}
\newtheorem{meta-theorem}[theorem]{Meta-Theorem}

\newtheorem{remark}[theorem]{Remark}

\usepackage[capitalize, nameinlink,noabbrev]{cleveref}

\crefname{theorem}{Theorem}{Theorems}
\crefname{proposition}{Proposition}{Propositions}
\crefname{observation}{Observation}{Observations}
\crefname{lemma}{Lemma}{Lemmas}
\crefname{claim}{Claim}{Claims}
\crefname{problem}{Problem}{Problems}
\crefname{conjecture}{Conjecture}{Conjectures}
\crefname{question}{Question}{Questions}
\crefname{example}{Example}{Examples}
\crefname{fact}{Fact}{Facts}

\definecolor{darkgreen}{rgb}{0,0.5,0}

\usepackage{algcompatible}
\algnewcommand\algorithmicswitch{\textbf{switch}}
\algnewcommand\algorithmiccase{\textbf{case}}

\algdef{SE}[SWITCH]{Switch}{EndSwitch}[1]{\algorithmicswitch\ #1\ \algorithmicdo}{\algorithmicend\ \algorithmicswitch}%
\algdef{SE}[CASE]{Case}{EndCase}[1]{\algorithmiccase\ #1}{\algorithmicend\ \algorithmiccase}%
\algtext*{EndSwitch}%
\algtext*{EndCase}%

\newcommand{\polylog}{\operatorname{polylog}}

\newcommand{\poly}{\operatorname{poly}}

\renewcommand{\phi}{\varphi}

\renewcommand{\paragraph}[1]{\vspace{0.15cm}\noindent {\bf #1}:}

\newcommand{\FullOrShort}{full}
\ifthenelse{\equal{\FullOrShort}{full}}{
  
  \newcommand{\fullOnly}[1]{#1}
  \newcommand{\shortOnly}[1]{}

  }{

    \newcommand{\fullOnly}[1]{}
    \newcommand{\IncludePictures}[1]{}
   
  }

\newcommand{\Pot}

\usepackage{algorithm}
\usepackage[noend]{algpseudocode}

\newlist{invariants}{enumerate}{1}
\setlist[invariants,1]{
  label=(\thesubsection.\arabic*),
  ref=\thesubsection.\arabic*,
  leftmargin=*
}
\crefname{invariantsi}{Invariant}{Invariants}
\Crefname{invariantsi}{Invariant}{Invariants}
\creflabelformat{invariantsi}{#2#1#3}\usepackage{graphicx} 
\usepackage{amsmath}

\title{Batch-Dynamic Set Cover: Parallel and Distributed}
    \author{Mohsen Ghaffari \\ \small MIT \\ \small ghaffari@mit.edu
    \and
    Jaehyun Koo \\ \small MIT \\ \small koosaga@mit.edu}
\date{}

\begin{document}
\maketitle
\begin{abstract}
We give near-optimal batch-dynamic algorithms that maintain an $O(\log n)$-approximate set cover,
in both the parallel and the distributed settings.
In the parallel setting, each batch of element insertions and deletions is processed
in $\textit{poly}(\log n)$ depth, with high probability,
using $O(f\log n)$ amortized expected work per update,
where $f$ is the maximum number of sets containing an element.
In the distributed setting, we use a Monte Carlo algorithm that processes each batch in $\textit{poly}(\log n)$ rounds
using $O(f\log n)$ amortized expected communication and computation per update.
At the end of every distributed phase, the maintained cover is $O(\log n)$-approximate with high probability; the parallel algorithm always maintains an $O(\log n)$-approximate cover after processing a batch.
Both algorithms work against an adaptive adversary that may choose each batch based on the update and output histories of all previous batches.
These bounds are a near-ideal extension of the sequential dynamic algorithms---e.g., Gupta et al. [STOC'17]---which
achieve an $O(\log n)$ approximation with $O(f\log n)$ amortized time per update.
Those sequential algorithms handle one update at a time and bound only the total work.
Ours handle arbitrarily many simultaneous updates with the same amortized work,
and compress the processing of each batch into $\textit{poly}(\log n)$ depth or rounds.
\end{abstract}
\thispagestyle{empty}

{
\tableofcontents
\thispagestyle{empty}
}
\newpage
\setcounter{page}{1}
\section{Introduction}

\subsection{Background: Dynamic Set Cover}

Dynamic algorithms enable us to adapt a solution quickly as the input changes, without recomputing it from scratch. This capability is increasingly important in real-world systems, where networks, data sets, and service demands evolve continuously. Dynamic algorithms have become one of the most active areas in modern algorithm design. Yet most work assumes a single processor and handles updates one at a time. The emerging area of \emph{batch-dynamic parallel algorithms} aims to address this gap by processing updates---even large simultaneous batches of them---with low depth and near-sequential total work~\cite{TsengDhulipalaBlelloch19,AcarEtAl19Connectivity,AcarEtAl20Trees,AndersonBlellochTangwongsan20,DhulipalaEtAl20,DhulipalaLiuShunYu21,WangYuGuShun21,TsengDhulipalaShun22,LiuEtAl22,AndersonBlelloch24,GhaffariTrygub24,GhaffariKoo25Coreness,GhaffariKoo25Spanners,BlellochBrady25,ZhaoEtAl25}, and this paper contributes to this line of work. A nascent line of work also studies batch-dynamic algorithms in distributed models~\cite{FoersterEtAl21,ghaffari2025dynamic}. Our paper gives a unified batch-dynamic set cover algorithm with near-ideal resource bounds in both the parallel and distributed settings.

\paragraph{Set cover and its dynamic formulation}
The set cover problem is a fundamental optimization problem with applications throughout operations research, data analysis, and network design, and a central testing ground for approximation algorithms~\cite{Vazirani01}. In its weighted formulation, an instance consists of a universe $\mathcal{U}$ of $n$ elements and a family $\mathcal{F}$ of $m$ subsets of $\mathcal{U}$, where each set $S\in\mathcal{F}$ has a cost $c(S)\in[1/C,1]$, where we assume $C \in [1, \text{poly}(n)]$. Given a set $A\subseteq\mathcal{U}$ of \emph{active} elements, the objective is to choose a minimum-cost subfamily whose union contains $A$. The \emph{frequency} of an element is the number of sets containing it, and we write $f$ for the maximum frequency. In the dynamic problem, elements are inserted into or deleted from $A$, and after every update the algorithm must maintain a low-cost cover of the current active elements.

\paragraph{Sequential dynamic state of the art}
There is by now a substantial literature on sequential dynamic set cover~\cite{gupta2017online,AbboudEtAl19,BhattacharyaHenzingerItaliano15,BhattacharyaHenzingerNanongkai19,BhattacharyaEtAl21,AssadiSolomon21}. As in the static setting, it broadly separates into two regimes. When $f$ is small, dynamizations of the primal--dual method target an $O(f)$-approximation; see Section~\ref{sec:other-related-work} for prior work on parallel dynamic algorithms in this regime. More generally, for arbitrary $f$---and especially when $f$ is large---the relevant benchmark is the logarithmic approximation of greedy. The headline result in this latter regime is due to Gupta, Krishnaswamy, Kumar, and Panigrahi~\cite{gupta2017online}: they maintain an $O(\log n)$-approximate weighted set cover in $O(f\log n)$ amortized time per element insertion or deletion.

This linear dependence on $f$ is not merely an artifact: Abboud et al.~\cite{AbboudEtAl19} showed, assuming the Strong Exponential Time Hypothesis, that for every constant $\epsilon>0$, an algorithm with $O(f^{1-\epsilon})$ amortized update time must incur an $\Omega(n^\delta)$ approximation factor for some constant $\delta>0$. Thus, unlike several related dynamic graph problems---including approximate vertex cover, matching, and graph spanners---general set cover cannot simultaneously have a polylogarithmic approximation and update time independent of $f$. This leaves open a different and practically important possibility: keep the unavoidable $f$ factor in the \emph{total work}, but use parallelism to make the processing time only polylogarithmic.

\paragraph{Parallelization and batch dynamics}
Can the ideas behind sequential dynamic set cover algorithms be parallelized and extended to process many updates simultaneously? There are two distinct goals.
\begin{enumerate}[label=(\arabic*)]
    \item Even for a batch of size one, directly executing the sequential algorithm inherits its $O(f\log n)$ amortized update cost as depth. A genuine parallelization should reduce the processing depth---or, in the distributed setting, the round complexity---to polylogarithmic, independent of $f$, while preserving the near-optimal $O(f\log n)$ total work per update.
    \item For a large batch, essentially the same polylogarithmic depth or round bound should continue to hold, independent of the batch size, while the total work---and, in the distributed setting, the aggregate communication and computation---scales naturally with the number of updates.
\end{enumerate}
Neither goal follows directly from the sequential algorithms. At a high level, their repair process is both dependent and nonlocal. The greedy-style algorithm of Gupta et al. repairs violated density invariants one set at a time, and the resulting element movements can zigzag between higher and lower layers: one repair moves many elements, creates new violations, and triggers further repairs in either direction. The analysis controls only the total repair work over an update sequence, yielding an $O(f\log n)$ amortized bound per update; it does not bound the length of the dependency chain within a single update. With a batch, simultaneous repairs may additionally compete for the same elements. These dependencies obstruct low depth in the parallel setting, while resolving them over the incidence graph can require coordination that is not locally available in the distributed setting. Thus, the sequential update-time bound alone says little about the depth of processing a batch or the communication needed to do so. We return later to the ideas that overcome these barriers.

\paragraph{A motivating parallel and distributed example}
The need for both computational models, and for processing simultaneous updates, is already visible in the following application scenario. Consider a wireless network whose base stations or access points have fixed coverage regions. At any moment, each connected device is covered by the stations that can hear it; powering a station incurs a cost, so the operator would like to keep a minimum-cost collection of stations active while serving every connected device. Here, stations are sets and devices are elements. Devices may arrive or depart in large bursts---for example, when a train reaches a station or an event ends---so the cover must adapt to a batch quickly. A controller with shared access to all attachment changes suggests the parallel model, whereas stations coordinating locally through the devices in their coverage regions suggest the distributed model. Base-station sleep scheduling and sensor-network lifetime have indeed been studied through closely related covering formulations~\cite{NiuEtAl10,OhSonKrishnamachari13,SlijepcevicPotkonjak01,CardeiDu05}. The example is only illustrative: real deployments also impose capacity and quality-of-service constraints. With the aim of generality, we do not tackle these domain-specific issues and focus instead on the more general, abstract set cover formulation.

\subsection{Our Results}

We develop a new batch-dynamic framework for set cover that preserves the $O(f\log n)$ amortized per-update efficiency of Gupta et al. while processing arbitrary batches in polylogarithmic parallel depth or distributed rounds. All guarantees hold against an adaptive adversary: after observing the algorithm's outputs for all completed batches, it may choose the updates in the next batch as an arbitrary function of those outputs and the preceding update history. The adversary does not otherwise observe the algorithm's private random bits.

\subsubsection{Parallel Algorithm}
We work in the standard work--depth model, in the arbitrary CRCW variant of the PRAM~\cite{JaJa92,Blelloch96}, where processors operate synchronously and may access a common memory.\footnote{We believe that the arbitrary CRCW PRAM can be replaced by a weaker variant, such as EREW, at the cost of an additional $O(\log n)$ factor in the depth while preserving the same asymptotic work bound. Our write-up does not develop this refinement and prioritizes simplicity.} The \emph{work} $W$ is the total number of primitive operations performed by all processors, while the \emph{depth} $D$ is the length of the longest chain of dependent operations, or equivalently the running time with sufficiently many processors. By Brent's principle~\cite{Brent74}, a computation with work $W$ and depth $D$ can be scheduled on $p$ processors in $O(W/p+D)$ time. The central goal is therefore a $p$-fold speedup whenever the batch is large enough: the work should match the best sequential algorithm, while the depth should be polylogarithmic.

\begin{restatable}{theorem}{algA}\label{thm:algA}(\textbf{Parallel Batch-Dynamic Set Cover})
    There is a randomized batch-dynamic algorithm that maintains an explicit $O(\log n)$-approximate weighted set cover. It supports a batch of element insertions and deletions using $O(f\log n)$ expected amortized work per updated element and $O(\log^3(mn))$ worst-case depth with high probability for the entire batch.\footnote{Throughout, ``with high probability'' means with probability at least $1-1/\poly(n)$. The stated depth and round-complexity bounds hold per batch. We assume that an execution contains at most $\poly(n)$ batches; by choosing the constant in each per-batch failure exponent sufficiently large, a union bound implies that these bounds hold for every batch in the execution with high probability.} The algorithm works against an adaptive adversary that may choose each batch based on the update and output histories of all previous batches.
\end{restatable}

Across any sequence of batches containing $B$ updated elements in total, the expected total work is $O(Bf\log n)$, matching the sequential bound update for update, whereas the depth of each batch is independent of its size and of $f$. Subject to the standard work--depth scheduling bound, a batch of size $b$ therefore has amortized expected running time $O(bf\log n/p+\log^3(mn))$ on $p$ processors. Thus, the theorem preserves the sequential amortized efficiency while extending it to simultaneous updates and low-depth parallelism.

\subsubsection{Distributed Algorithm}
We work in the standard message-passing model of distributed computing with bounded message sizes, sometimes called \textsf{CONGEST}~\cite{doi:10.1137/1.9780898719772}, placing one processor at each node of the network. In each round, we allow every pair of adjacent processors to exchange one word of $O(\log(m+n))$ bits in each direction. We measure three resources: the number of rounds until the batch has been processed, the \emph{communication complexity} (the total number of words or messages sent), and the \emph{computation complexity} (the aggregate local computation over all processors).

We represent the set-cover instance by its natural bipartite incidence graph, as is standard in distributed set cover~\cite{10.1145/2742012,even_et_al:LIPIcs.DISC.2018.22}. We place a persistent processor at every set $S\in\mathcal{F}$. For each element $e\in\mathcal{U}$, we assume that its processor and incidence edges are available while $e$ is active and while we process a departure request from $e$. Whenever it is available, the processor for $e$ is adjacent to exactly the processors for the sets $S$ containing $e$, and we run the \textsf{CONGEST} model on this graph. This representation also mirrors the wireless example above: a station communicates with the devices in its coverage region.

We model both insertions and deletions as update requests rather than instantaneous changes or abrupt failures. When an insertion request arrives, we make the element processor and its incidence edges available for communication while the request is pending and being processed. Similarly, after a deletion request arrives, we keep the element processor and its incidence edges available until we have processed and acknowledged the request. We consider an insertion or deletion to have taken effect only once we have processed its request. After acknowledging a deletion, we do not allow communication to originate from or pass through that element processor unless a subsequent insertion request makes it available again.

To synchronize the processing of updates, we divide time into phases of a prescribed length $R=\Theta(\log^2(mn))$,
which we assume is known to all processors. At the beginning of each phase, we freeze a batch containing all requests that arrived before that phase began, and we process exactly this batch during the phase. Requests arriving during the phase wait for the next one. We run the distributed procedure for the prescribed $R$ rounds and then advance to the next phase in lockstep. Thus, every request waits for less than one phase and is processed during the next phase, giving a latency of at most $2R$ rounds.

This scheduling gives a Monte Carlo algorithm. At the end of each phase, with high probability, we have an explicit $O(\log n)$-approximate cover with respect to all updates processed through that phase. In the low-probability failure event, the procedure may not have completed all of its randomized subroutines within the prescribed phase. Beyond latency, we also seek small total communication and computation per updated element, rather than repeatedly touching every currently available incidence edge.

\begin{restatable}{theorem}{algAD}\label{thm:algAD}(\textbf{Distributed Batch-Dynamic Set Cover})
    There is a randomized Monte Carlo batch-dynamic algorithm in the \textsf{CONGEST} model that, at the end of each phase, maintains an explicit $O(\log n)$-approximate weighted set cover with high probability. It supports a batch of element insertions and deletions using $O(f\log n)$ expected amortized messages and $O(f\log n)$ expected amortized aggregate computation per updated element. Each phase consists of $R=\Theta(\log^2(mn))$ rounds, and every request is processed within at most $2R$ rounds of its arrival. The algorithm works against an adaptive adversary that may choose each batch based on the update and output histories of all previous batches.
\end{restatable}

Thus, the distributed algorithm retains the same near-optimal per-update resource bound as both the sequential and parallel algorithms, while its round complexity is polylogarithmic and independent of the batch size and of $f$. In particular, the unavoidable frequency dependence appears only in the aggregate amount of communication and computation, not in the time needed to process the batch.

\subsection{Method Overview}\label{sec:method-overview}

\paragraph{The sequential starting point and its limitations}
The algorithm of Gupta et al.~\cite{gupta2017online} organizes elements into geometrically spaced density levels and restores its invariants by moving elements between levels. A single move may change the density or ownership conditions of other sets, causing their elements to move to higher or lower levels in turn. This cascade is not monotone: element movements can zigzag between higher and lower layers, and the algorithm processes the resulting violations one set at a time. Over $T$ updates, their potential-function analysis bounds the total element-level movement by $O(T\log n)$, and hence the total repair work by $O(Tf\log n)$. However, it does not bound the length of the dependency chain within one update, nor does it specify how competing repairs created by a batch should be performed simultaneously.

\paragraph{A stable top-down sweep}
Our first change is to replace this unconstrained repair process with a uniform sweep from the highest level to the lowest. When processing level $j$, we repair all relevant violations and then never revisit that level during the batch. Making this possible requires changing the maintained density invariant: rather than controlling the number of elements of a set at exactly level $j$, we control its cumulative number of elements in levels $j$ and below, namely $|S\cap(E_0\cup\cdots\cup E_j)|$. After level $j+1$ has been processed, repairing the next level $j$ may move elements into $E_{j+1}$, thereby breaking an exact-level invariant that was already restored; by contrast, such a move does not change any already-processed cumulative prefix. We first move elements upward to repair sets that violate this cumulative upper bound, and then lazily pass downward those level-$j$ elements whose owners no longer have sufficient support. Both types of movement leave the cumulative counts at levels above $j$ unchanged. Consequently, after levels $j+1$ and above have been processed, they remain stable throughout the rest of the sweep. This converts the potentially zigzagging dependency chain into $O(\log(mn))$ ordered phases.

\paragraph{Resolving simultaneous repairs with \textsc{MaNIS}}
The sweep removes dependencies across levels, but a second obstacle remains within a level: many sets can violate the upper bound simultaneously, and overlapping sets may compete to move or own the same elements. This conflict does not arise in the same form in the sequential algorithm, which repairs one set at a time. At level $j$, we form a bipartite graph between the violating sets and their incident elements in $E_0\cup\cdots\cup E_j$. A modified maximal-nearly-independent-set (\textsc{MaNIS}) primitive from static parallel set cover~\cite{10.1145/1989493.1989497} selects a subfamily of sets and a collection $K$ of elements, assigning each element of $K$ to a unique selected set. We augment its output so that, for every selected set $S$, all elements in $S\cap(E_0\cup\cdots\cup E_j)$ belong to $K$; meanwhile, every unselected violating set has at least a $1/5$ fraction of its elements in $K$. We then move all elements of $K$ to level $j+1$. By the already-established cumulative invariant at level $j+1$, before the call each violating set contains at most $(5/4)^{j+1}c(S)$ elements in levels at most $j$. A selected set loses all of these elements, while an unselected set retains at most $\frac45(5/4)^{j+1}c(S)=(5/4)^jc(S)$, exactly the desired bound; this identity is the reason for the base $5/4$. Thus one \textsc{MaNIS} invocation repairs all upper-bound violations at the current level, without assigning an element to competing owners. The primitive has both a work-efficient low-depth PRAM implementation and a direct low-round \textsf{CONGEST} implementation on the same incidence graph.

\paragraph{Retaining work efficiency}
Parallelizing the repairs would be of limited value if it required repeatedly scanning the entire set system. We therefore adapt the potential argument of Gupta et al. to the ordered sweep. A token accounting charges upward movements to the sets that lose elements and uses those accumulated tokens to pay for later downward movements, proving that the total level distance traveled by all elements is $O(T\log n)$ over any sequence containing $T$ element updates. Since an element participates in at most $f$ sets, maintaining all affected incidences costs $O(Tf\log n)$ work. The same movement bound also pays for the \textsc{MaNIS} calls. For a call at level $j$, let $G_j$ be its bipartite input graph and let $K_j$ be the elements moved upward. Because every violating set loses at least a $1/5$ fraction of its neighbors and each element belongs to at most $f$ sets, $|E(G_j)|\le 5f|K_j|$. The movement bound gives $\sum_j|K_j|=O(T\log n)$ over all calls, so the total size---and hence the total work---of all \textsc{MaNIS} instances is $O(Tf\log n)$. The resulting abstract algorithm is therefore shared by the parallel and distributed settings: only the implementation of its batch primitives changes. It retains $O(f\log n)$ expected amortized work---and, in the distributed setting, aggregate computation and communication---per updated element, while reducing the depth and round complexity of an entire batch to polylogarithmic, independent of both $f$ and the batch size.

\subsection{Other Related Work}\label{sec:other-related-work}

\paragraph{Static parallel algorithms for set cover}
Parallel approximation algorithms for static set cover have a long history. Berger, Rompel, and Shor gave early efficient \textsf{NC} algorithms for set cover~\cite{BergerRompelShor89}, and Rajagopalan and Vazirani developed randomized primal--dual \textsf{RNC} algorithms for set cover and covering integer programs~\cite{RajagopalanVazirani98}. Blelloch, Peng, and Tangwongsan later obtained a randomized $(1+\epsilon)H_n$-approximation, where $H_n=\sum_{i=1}^n 1/i$ is the $n$th harmonic number, with work linear in the incidence representation and polylogarithmic depth~\cite{10.1145/1989493.1989497}; we use their \textsc{MaNIS} algorithm as the within-level contention primitive described in Section~\ref{sec:method-overview}. More recently, Dhulipala, Dinitz, \L{}acki, and Mitrovi\'c gave, among other PRAM and MPC results, a linear-work, $O(\log n)$-depth $O(f)$-approximation for unweighted set cover on the CRCW PRAM~\cite{DhulipalaDinitzLackiMitrovic24}. These algorithms process one static instance; our objective is instead to retain near-sequential work per update while processing a dynamic batch in polylogarithmic depth.

\paragraph{Static distributed algorithms for set cover}
Static distributed algorithms usually run on the bipartite incidence graph, and much of this literature uses the \textsf{CONGEST} model. Early work includes the local-information primal--dual method of Khuller, Vishkin, and Young~\cite{KhullerVishkinYoung94} and the deterministic algorithm of \AA strand and Suomela for weighted set cover in anonymous networks~\cite{AstrandSuomela10}. Kuhn, Moscibroda, and Wattenhofer developed small-message algorithms for general covering and packing problems and established fundamental locality lower bounds~\cite{10.1145/2742012}. Writing $\Delta$ for the maximum set size, Even, Ghaffari, and Medina gave a deterministic $f(1+\epsilon)$-approximation in $O(\log(f\Delta)/(\epsilon\log\log(f\Delta)))$ \textsf{CONGEST} rounds~\cite{even_et_al:LIPIcs.DISC.2018.22}; Ben-Basat et al. extended this locality-optimal approach to weighted bounded-frequency set cover~\cite{benbasat_et_al:LIPIcs.DISC.2019.5}. More recent work obtains near-greedy deterministic approximations through local distributed rounding~\cite{FaourEtAl23} and studies message-efficient static set cover in the $\mathsf{KT}_0$-\textsf{CONGEST} model~\cite{GotteEtAl23}. These results concern a fixed instance and generally optimize rounds or total messages for a one-time computation, rather than communication and computation per update.

\paragraph{Parallel dynamics for bounded-frequency set cover}
When the frequency $f$ is small, set cover admits an $O(f)$-approximation through a standard reduction to maximal matching in a rank-$f$ hypergraph: sets become vertices, active elements become hyperedges, and the vertices incident to a maximal matching form a set cover. Consequently, parallel batch-dynamic algorithms for hypergraph maximal matching yield parallel batch-dynamic algorithms for set cover in this regime~\cite{GhaffariTrygub24,BlellochBrady25}. In particular, Blelloch and Brady obtain an $O(f)$-approximate cover using $O(f^3)$ expected amortized work per element update and polylogarithmic depth per batch~\cite{BlellochBrady25}. These results are well suited to small $f$; our focus is the complementary regime of arbitrary $f$, where the goal is an $O(\log n)$ approximation with work matching the best sequential dynamic bound.

\paragraph{Further refinements in sequential dynamic set cover}
Since the work of Gupta et al., the sequential theory has been refined along several largely orthogonal directions. In the bounded-frequency regime, a sequence of results improved the approximation and update time~\cite{AbboudEtAl19,BhattacharyaHenzingerNanongkai19,BhattacharyaEtAl21,AssadiSolomon21}, culminating in a $(1+\epsilon)f$-approximation with update time nearly linear in $f$~\cite{BukovSolomonZhang25}. For the more general regime of arbitrary $f$, Solomon and Uzrad obtained the near-tight $(1+\epsilon)\ln n$ approximation together with low amortized recourse~\cite{10.1145/3564246.3585211}, and Solomon, Uzrad, and Zhang subsequently deamortized this guarantee to worst-case $O_\epsilon(f\log n)$ update time~\cite{SolomonUzradZhang24}. Other work has focused primarily on stability, including bounded recourse for dynamic submodular cover~\cite{GuptaLevin20} and competitive recourse via positive-body chasing~\cite{BhattacharyaBuchbinderLevinSaranurak23}. Most recently, worst-case recourse has been combined with worst-case update-time guarantees, through both a black-box transformation with a loss in approximation~\cite{SolomonUzrad26} and direct algorithms giving $O(\log n)$ recourse and $f\,\polylog n$ update time in both approximation regimes~\cite{BhattacharyaCenPanigrahi26}. These developments sharpen the guarantees for processing individual updates, but do not address our core questions of polylogarithmic parallel depth and simultaneous batches.

\paragraph{Dynamic distributed algorithms}
Dynamic distributed algorithms have been developed for spanners~\cite{Elkin07,BaswanaKhuranaSarkar12}, maximal independent set~\cite{CensorHillelHaramatyKarnin16}, sparse-network representations~\cite{KaplanSolomon18}, and symmetry breaking~\cite{AntakiLiuSolomon22}; see also the input-dynamic framework of~\cite{FoersterEtAl21}. With limited exceptions---notably Antaki, Liu, and Solomon, who relate message complexity to centralized update time---these works process one topology change at a time and do not target arbitrary batches with polylogarithmic rounds and aggregate computation and communication proportional to the number of updates. Our distributed algorithm matches the $O(f\log n)$ expected amortized resource bound per updated element of the sequential and parallel algorithms, while processing an arbitrary batch in polylogarithmic rounds.

\section{Preliminaries}
\subsection{Hash Tables}
We use the parallel randomized hash table introduced in Gil et al.~\cite{gil1991towards} for maintaining a dictionary. The parallel randomized hash table of \cite{gil1991towards} supports batch insertion and batch deletion of elements, each of them being a pair of key and value. The hash table supports batch find queries, which means that for each query, it finds the element that matches the query key, or states that such an element does not exist. The algorithm uses $O(1)$ expected work per element in update or query, and $O(\log n)$ depth w.h.p. for each batch operation, where $n$ is the maximum number of elements in the hash table.

\paragraph{Listing of Hash Tables} We additionally implement the listing feature to the hash table of~\cite{gil1991towards} that returns an array containing each distinct element in the hash table. The algorithm uses $O(n)$ work and $O(\log n)$ depth when there are $n$ distinct elements. This augmentation introduces the additional cost of $O(1)$ expected amortized work per element in update. 

To implement this feature, we augment each hash table with an auxiliary dynamic array storing its elements, together with an occupancy bit for each slot. Each dictionary entry additionally stores the index of its array slot. Batch insertions append new elements using prefix sums to assign distinct positions, while batch deletions mark the corresponding slots as empty. Whenever a listing request arrives, we compact the surviving elements, update the stored indices. To construct the output array, we copy the elements from the auxiliary array and uniformly randomly permute them using fresh randomness. This requires $O(n)$ expected work and $O(\log n)$ depth w.h.p. on a \textsf{CRCW PRAM}, using the algorithm described in the \textit{Random Permutation via Rotations} paragraph of~\cite[Section~5.1]{shun2015sequential}. We return the resulting array. The output order is independent of the hash table's internal randomness, so we reveal no information about that randomness to an adaptive adversary.

Since the cost of each rebuild can be charged to at most one insertions or deletions, along with the $O(n)$ work for the listing itself, this augmentation can be done with additional $O(1)$ expected amortized work per element in update. The procedure can be implemented in $O(\log n)$ depth with parallel prefix sum and compaction.

\subsection{Static Maximal Nearly Independent Set Computation}

We use the static parallel algorithm of Blelloch et al.~\cite{10.1145/1989493.1989497} for computing a maximal nearly independent set (\textsc{MaNIS}). Specifically, we use their ranked $(\epsilon,3\epsilon)$-\textsc{MaNIS} algorithm with a slight modification. We write $N(v)$ for the neighborhood of a vertex $v$ and $\deg_F(v)$ for its degree with respect to an edge set $F$.

\begin{lemma}[\textsc{MaNIS}]\label{lem:manis}
Let $\epsilon \in (0,1/4)$. Given a bipartite graph $G=(A\cup B,E)$ represented as an array of vertices in $A$, each with a pointer to an array of integer identifiers for its neighbors in $B$, let $D(a)=\deg_G(a)$ denote the original degree of each $a\in A$. There is a randomized algorithm that computes a set $J=\{s_1,s_2,\ldots,s_k\}\subseteq A$ and an edge set $F\subseteq E$ with the following properties. Let $K\subseteq B$ be the set of vertices incident to at least one edge in $F$. Then:
\begin{itemize}
    \item for every $v\in K$, $\deg_F(v)=1$;
    \item for every $v\in J$, $\deg_F(v)\ge (1-4\epsilon)\deg_G(v)$ and $N(v) \subseteq K$;
    \item for every $v\in A\setminus J$, $\deg_F(v)=0$ and
    $|N(v)\setminus K|\le (1-\epsilon)\deg_G(v)$.
\end{itemize}
The algorithm uses $O(\epsilon^{-2}|E|)$ expected work and $O(\epsilon^{-2}\log^2|E|)$ worst-case depth w.h.p.. It outputs $J$ and, for each $s_i\in J$, an array of the edges in $F$ incident to $s_i$.
\end{lemma}

\begin{proof}
By~\cite[Lemma~2.1]{10.1145/1989493.1989497}, we can construct a packed representation of $G$ using $O(|E|)$ work and $O(\log^2|E|)$ depth w.h.p.

We then apply~\cite[Algorithm~3.1]{10.1145/1989493.1989497}, which computes a ranked $(\epsilon,3\epsilon)$-\textsc{MaNIS}. In line~3, each vertex $a\in J^{(t)}$ collects the neighbors $b\in B^{(t)}$ satisfying $\varphi^{(t)}(b)=a$ and adds the corresponding edges to $F$. However, this alone does not guarantee that $F$ covers all remaining neighbors of $J^{(t)}$.

Before proceeding to line~4, we therefore perform an additional assignment step. Each vertex $b\in N_{G^{(t)}}(J^{(t)})$ not yet covered by $F$ is assigned to its neighbor $a\in J^{(t)}$ with maximum $x_a$. We add $(a,b)$ to $F$ and set $\varphi^{(t)}(b)=a$. This step only adds edges to $F$, so $\deg_F(v)\ge (1-4\epsilon)\deg_G(v)$ continues to hold for each selected vertex $v$. Moreover, all vertices in $N_{G^{(t)}}(J^{(t)})$ now belong to $K$. For each selected vertex $a$, we then construct the array of neighbors $b\in N(a)$ satisfying $\varphi^{(t)}(b)=a$ using parallel prefix sums and compaction. We then continue to line~4.

Since $N_{G^{(t)}}(J^{(t)})\subseteq K$ holds for every $t$, each vertex $a\in A^{(t)}\setminus A^{(t+1)}$ satisfies $(1-\epsilon)D(a)>|N_{G^{(t)}}(a)\cap B^{(t+1)}|\ge |N_{G^{(t)}}(a)\setminus K|$.

By~\cite[Lemma~3.5]{10.1145/1989493.1989497}, the expected number of remaining edges decreases by a multiplicative factor of at most $1-\epsilon^2/8$ in each iteration. Since each iteration uses fresh randomness, the expected number of edges remaining after $t$ iterations is at most $|E|(1-\epsilon^2/8)^t\le |E|e^{-\epsilon^2t/8}$. Thus, after $O(\epsilon^{-2}\log|E|)$ iterations, this expectation is at most $\text{poly}(|E|^{-1})$. By Markov's inequality, the algorithm terminates within this many iterations w.h.p.

Including the additional assignment step, each iteration uses $O(\Phi^{(t)})$ work and $O(\log\Phi^{(t)})$ depth deterministically. Combining these bounds with the analysis in the final paragraph of Section~3 of~\cite{10.1145/1989493.1989497}, the algorithm uses $O(\epsilon^{-2}|E|)$ expected work and $O(\epsilon^{-2}\log^2|E|)$ worst-case depth w.h.p.
\end{proof}

We next observe that essentially the same algorithm, implemented appropriately on the bipartite communication graph, works in the distributed model as well.

\begin{lemma}\label{lem:manis-congest}
The algorithm of \cref{lem:manis} can be implemented in the randomized \textsf{CONGEST} model on $G$ using $O(\epsilon^{-2}|E|)$ expected messages and $O(\epsilon^{-2}|E|)$ expected total computation. It terminates within $O(\epsilon^{-2}\log|E|)$ rounds w.h.p. Upon termination, every vertex in $A$ knows whether it belongs to $J$, and each vertex in $J$ stores an array of its incident edges in $F$.
\end{lemma}

\begin{proof}
We run the iterations of~\cite[Algorithm~3.1]{10.1145/1989493.1989497} on the current subgraph $G^{(t)}$. An iteration takes $O(1)$ rounds. First, every active vertex $a\in A^{(t)}$ chooses an $O(\log |V|)$-bit random priority $x_a$ and sends it to its active neighbors. Each $b\in B^{(t)}$ locally identifies the neighbor of maximum priority and sends a vote back along its incident edges. Thus, every $a$ can locally count its votes, decide whether it belongs to $J^{(t)}$, and announce this decision to its neighbors. The random priorities, vertex identifiers, and all flags used here fit in an $O(\log |V|)$-bit \textsf{CONGEST} message.

The additional assignment step is local as well. Once a vertex $b$ learns which of its neighbors belong to $J^{(t)}$, it assigns itself to the one of maximum priority, if one exists, and notifies that neighbor. These notifications define the unique edge of $F$ incident to $b$ and allow each selected vertex to store its incident $F$-edges. The vertices of $B$ adjacent to $J^{(t)}$ then announce their removal. Every remaining vertex $a\in A^{(t)}$ can consequently update its current degree, compare it with $(1-\epsilon)D(a)$, and notify its neighbors if it leaves the active graph. Hence graph cleanup also takes only $O(1)$ rounds and requires no global aggregation.

In iteration $t$, each active edge carries only $O(1)$ messages and is examined only $O(1)$ times, so the message and local-computation costs are $O(\Phi^{(t)})$, where $\Phi^{(t)}=|E^{(t)}|$. The proof of~\cite[Lemma~3.5]{10.1145/1989493.1989497} depends only on these random choices and logical updates, and therefore applies unchanged: $\mathbf{E}[\Phi^{(t+1)}]\le (1-\epsilon^2/8)\Phi^{(t)}$. Summing this geometric decrease over all iterations gives $O(\epsilon^{-2}|E|)$ expected messages and total computation. The same bound implies, by Markov's inequality, that no active edge remains after $O(\epsilon^{-2}\log |E|)$ iterations w.h.p. Since each iteration takes $O(1)$ rounds, the claimed round bound follows.
\end{proof}

\section{$O(\log n)$-approximation}
\subsection{Definitions and Data Structure}
The algorithm maintains a partition $A=E_0\cup\cdots\cup E_k$ of the active elements, where $k=\Theta(\log (Cn)) = \Theta(\log n)$. We say that an active element $e$ is at level $i$ if $e\in E_i$. For each element $e\in A$, we assign a set $S\in\mathcal{F}$ containing $e$ as its \textit{owner}, denoted by $\textsc{Owner}(e)$. We maintain the partition and the ownership assignment subject to the following invariants:
\begin{invariants}
    \item\label{inv:upper-bound}
    For each set $S\in\mathcal{F}$ and each $i$, $|S\cap(E_0\cup\cdots\cup E_i)|\le (5/4)^i\cdot c(S)$.

    \item\label{inv:ownership}
    For each $i$ and each set $S\in\mathcal{F}$, all elements in $E_i$ has an owner, and the number of elements in $E_i$ owned by $S$ is either $0$ or at least $(5/4)^i\cdot c(S)/1000$.

    \item\label{inv:lower-bound}
    For each $e\in A$, let $S'\ni e$ be a minimum-cost set in $\mathcal{F}$ containing $e$, and let $l_{\mathrm{init}}(e)=\lfloor \frac{\log(1000)-\log c(S')}{\log(5/4)}\rfloor$. The level of $e$ is always at least $l_{\mathrm{init}}(e)$. \footnote{Although this invariant is unnecessary when $C\in[1,\operatorname{poly}(n)]$, we maintain it to show that it is possible to handle the general case $C=\omega(\operatorname{poly}(n))$, preserving the stated approximation factor and work bound while incurring only an additional $O(\log(Cn)/\log(nm))$ factor in depth and round bound.}
\end{invariants}

We output $\mathcal{S}=\{\textsc{Owner}(e)\mid e\in A\}$ as the set cover solution. Since every active element belongs to its owner, $\mathcal{S}$ is a valid cover of $A$. We show that $\mathcal{S}$ has an approximation ratio of $O(\log n)$.

\medskip
\noindent\textit{Note:} \Cref{thm:approx_correct1} shows a $1000(1+\ln n)$-approximation. The constants determining this approximation factor in the algorithm and analysis are chosen to prioritize readability and convenience. One can tune these constants to improve the approximation factor to $50H_n$; see Appendix~\ref{app:parameter-tuning} for details.

\begin{theorem}\label{thm:approx_correct1}
    $\mathcal{S}$ has an approximation ratio of $1000 (1 + \ln n)$.
\end{theorem}

\begin{proof}
For $e\in A$, define $\operatorname{price}(e)=\frac{1000}{(5/4)^{l(e)}}$, where $l(e)$ is its level. By \cref{inv:ownership}, each set $S\in\mathcal{S}$ owns at least $(5/4)^i\cdot c(S)/1000$ elements at some level $i$. Each of these elements has price $\frac{1000}{(5/4)^i}$, so the total price of elements owned by $S$ is at least $c(S)$, and we have $\operatorname{cost}(\mathcal{S})\le \sum_{e\in A}\operatorname{price}(e)$.

To bound the total price, let $\mathrm{OPT}=\{S_1,\ldots,S_l\}\subseteq\mathcal{F}$ be an optimal cover. Assign each active element to one set in $\mathrm{OPT}$ that contains it, and let $S_i'\subseteq S_i$ consist of the elements assigned to $S_i$. The subsets $S_1',\ldots,S_l'$ are pairwise disjoint and they cover $A$.

Fix $i\in[l]$, and order the elements of $S_i'$ by nonincreasing price as $e_1,\ldots,e_{|S_i'|}$. Since price decreases with level, the first $k$ elements all have level at most $l(e_k)$. These elements belong to $S_i$, so \cref{inv:upper-bound} gives $k\le (5/4)^{l(e_k)}\cdot c(S_i)$. Consequently, $\operatorname{price}(e_k)\le \frac{1000\cdot c(S_i)}{k}$.

Summing these bounds and using $|S_i'|\le n$, we obtain

\begin{align*}
\operatorname{cost}(\mathcal{S})
&\le \sum_{e\in A}\operatorname{price}(e) = \sum_{i=1}^{l}\sum_{k=1}^{|S_i'|}
    \operatorname{price}(e_k)\le 1000\sum_{i=1}^{l}c(S_i)
    \sum_{k=1}^{|S_i'|}\frac{1}{k}\\
&\le 1000(1+\ln n)\sum_{i=1}^{l}c(S_i)= 1000(1+\ln n)\operatorname{cost}(\mathrm{OPT}).
\end{align*}
\end{proof}

By \cref{thm:approx_correct1}, maintaining the invariants under batch insertions and deletions suffices. In the next section, we present a parallel algorithm that maintains these invariants.

\subsection{Algorithm}\label{sec:algA}
We first describe the high-level ideas of our algorithm and explain how it maintains the invariants. We defer implementation details and the efficiency analysis to later sections. Throughout this subsection, we suppress the time index $t$, since the maintained state may change multiple times while processing an update.

For a batch insertion, we initialize each inserted element $e$ as follows. Let $S'$ be a cheapest set containing $e$, as in \cref{inv:lower-bound}. We set $\textsc{Owner}(e)=S'$ and place $e$ at level $l_{\mathrm{init}}(e)$, which the largest integer $i$ satisfying $(5/4)^i\cdot c(S')/1000\le1$. This may violate \cref{inv:upper-bound}, but it preserves \cref{inv:ownership,inv:lower-bound}. We assume that $k$ is large enough that $l_{\mathrm{init}}(e)\le k$ for every element $e$.

For a batch deletion, we remove each deleted element from its level. This may violate \cref{inv:ownership}, but it preserves \cref{inv:upper-bound,inv:lower-bound}. After either type of update, we run the same sweep procedure to restore all invariants.

The sweep processes levels in decreasing order, from $k$ to $0$. Before processing level $j$, we assume that \cref{inv:upper-bound,inv:ownership} hold for every $i\ge j+1$. Our goal is to establish both invariants at level $j$ while preserving them at higher levels. We assume that $k$ is large enough that $|S\cap A_t|\le(5/4)^{k+1}\cdot c(S)$ for every set $S$, so both invariants hold initially at level $k+1$. The procedure preserves \cref{inv:lower-bound} throughout.

We process each level $j$ in two steps.

\paragraph{Step 1. Elevation via \textsc{MaNIS}} Let $\mathcal{F}'_j$ be the family of sets that violate \cref{inv:upper-bound} at level $j$. Since the invariant holds at level $j+1$, every $S\in\mathcal{F}'_j$ satisfies
\[
|S\cap(E_0\cup\cdots\cup E_j)|
\in
\bigl((5/4)^j\cdot c(S),
      (5/4)^{j+1}\cdot c(S)\bigr].
\]

We construct the bipartite incidence graph between $\mathcal{F}'_j$ and $E_0\cup\cdots\cup E_j$, with an edge $(S,e)$ if and only if $e\in S$. Applying \cref{lem:manis} with $\epsilon=1/5$ yields a family $J\subseteq\mathcal{F}'_j$ and a set $K\subseteq E_0\cup\cdots\cup E_j$ with the following properties:

\begin{itemize}
    \item The elements of $K$ are partitioned among the sets in $J$. The part assigned to each $S\in J$ is contained in $S$ and has size at least $\frac{1}{5}\cdot |S\cap(E_0\cup\cdots\cup E_j)| > 160\cdot (5/4)^{j+1}\cdot c(S)/1000$.

    \item Every $S\in\mathcal{F}'_j\setminus J$ satisfies $|(S\cap(E_0\cup\cdots\cup E_j))\setminus K| \le \frac{4}{5}\cdot |S\cap(E_0\cup\cdots\cup E_j)|$.

    \item Every $S\in J$ satisfies $(S\cap(E_0\cup\cdots\cup E_j))\setminus K = \emptyset$.
\end{itemize}


We move every element in $K$ to level $j+1$ and assign its ownership to a set in $J$, corresponding to the partition each element belonged in $K$. Every moved element increases its level from $\leq j$ to $j+1$, so \cref{inv:lower-bound} is preserved. Increasing levels also preserves any upper bound of the form
\[
|S\cap(E_0\cup\cdots\cup E_j)|<X(j),
\]

as the RHS is constant and LHS cannot increase. In particular, \cref{inv:upper-bound} remains valid at every level $i>j$.

To show that \cref{inv:upper-bound} now holds at level $j$, we consider three cases. Here, the level sets refer to the state before elevation.

\begin{itemize}
    \item If $S\notin\mathcal{F}'_j$, then $|S\cap(E_0\cup\cdots\cup E_j)|\le (5/4)^j\cdot c(S)$ already holds and is preserved.
    \item If $S\in\mathcal{F}'_j\setminus J$, then $|(S\cap(E_0\cup\cdots\cup E_j))\setminus K|\le \frac{4}{5}\cdot |S\cap(E_0\cup\cdots\cup E_j)|\le (5/4)^j\cdot c(S)$.
    \item If $S\in J$, then $(S\cap(E_0\cup\cdots\cup E_j))\setminus K=\emptyset$.
\end{itemize}

The operation also preserves \cref{inv:ownership} at every level $i>j$. Although some sets lose ownership of elements in $K$, those elements were previously at levels at most $j$. Thus, no set loses any owned elements at a higher level. We also note that each set that begins owning elements at level $j+1$ owns at least $160\cdot (5/4)^{j+1}\cdot c(S)/1000$ elements in $E_{j+1}$, which is $160$ times higher than the lower bound in \cref{inv:ownership}.

\paragraph{Step 2. Lazy resolution of \cref{inv:ownership}} For each element $e\in E_j$ whose owner $S=\textsc{Owner}(e)$ owns fewer than $(5/4)^j\cdot c(S)/1000$ elements of $E_j$, we declare them as unowned. Then, for all unowned elements in level $j$, we proceed as follows. If $l_{\mathrm{init}}(e)=j$, we reassign $e$ to a minimum-cost set containing it. Otherwise, we move $e$ to $E_{j-1}$, keeping it unowned. This preserves \cref{inv:lower-bound} and \cref{inv:upper-bound} at every level $i\ge j$, and establishes \cref{inv:ownership} at level $j$. If $j=0$, since $l_{\mathrm{init}}(e) \geq 0$, no element will move to $E_{j - 1}$.

This completes the description of the algorithm. We conclude with a property used in the efficiency analysis.
\begin{lemma}\label{lem:bounded_movement}
Throughout the algorithm, the level of each element $e$ lies in $[l_{\mathrm{init}}(e),l_{\mathrm{init}}(e)+O(\log n)]$.
\end{lemma}
\begin{proof}
    The level is always at least $l_{\mathrm{init}}(e)$ by \cref{inv:lower-bound}. Whenever an element $e$ is elevated to level $j+1$, some set $S\ni e$ satisfies $|S\cap(E_0\cup\cdots\cup E_j)|\ge (5/4)^j\cdot c(S)$ immediately before elevation. Let $S'$ be a minimum-cost set containing $e$. Since $c(S')\le c(S)$, we obtain $n\ge (5/4)^j\cdot c(S')$. Consequently, $j+1\le \frac{\log(n)-\log c(S')}{\log(5/4)}+1\le l_{\mathrm{init}}(e)+O(\log n)$.
\end{proof}

\subsection{Efficiency}
The efficiency of our algorithm is determined primarily by two operations: reassigning element levels and computing \textsc{MaNIS} using \cref{lem:manis}. We establish structural bounds on the efficiency of these operations here, and defer their precise implementation to the next section. First, following the ideas of~\cite{gupta2017online}, we bound the amortized number of level reassignments by $O(\log n)$ per each inserted or deleted element. We count movement between adjacent levels separately: moving an element from level $i$ to level $j$ incurs $|j-i|$ reassignments.

\begin{lemma}\label{lem:tokens_log}
Let $T$ be the total number of elements inserted or deleted throughout the algorithm. Define the \textbf{cost} of reassigning an element from level $i$ to level $j$ as $|j-i|$. The total cost of level reassignments is $O(T\log n)$.
\end{lemma}
\begin{proof}
Following~\cite{gupta2017online}, we say that the algorithm carries a nonnegative number of tokens. For each unit of level reassignment, we remove one token, which metaphorically means that we have paid for that computation cost. The rules for adding tokens are somewhat involved, but in short we are allowed to add at most $O(\log n)$ tokens per each inserted and deleted elements. Formally, the token scheme follows these rules:
\begin{itemize}
    \item Initially, the algorithm carries $0$ tokens.
    \item The algorithm must carry a nonnegative number of tokens at all times.
    \item When an element's level increases by $d>0$, we add $1000d$ tokens and then remove $d$ tokens for the reassignment cost.
    \item When an element's level decreases by $d>0$, we remove $1000d$ tokens and then remove another $d$ tokens for the reassignment cost.
    \item When an element is deleted, we add $1000$ tokens.
\end{itemize}

For each inserted element $e$, let $l_{\mathrm{last}}(e)$ denote its level immediately before deletion. Without loss of generality, assume that all elements are deleted at the end. The total number of tokens added, minus the $1000d$ tokens removed for each downward move of distance $d$, is exactly $1000\sum_e(l_{\mathrm{last}}(e)-l_{\mathrm{init}}(e)+1)$, where the sum ranges over insertion events. Since one token is removed for each unit of reassignment cost and the algorithm must always carry a nonnegative number of tokens, a valid token scheme bounds the total reassignment cost to this quantity. Together with \cref{lem:bounded_movement}, we obtain the upper bound $1000\sum_e(l_{\mathrm{last}}(e)-l_{\mathrm{init}}(e)+1)=O(T\log n)$.

We now describe how to maintain a valid token scheme. We say a token is \textit{put} over the set $S$ or an element $e \in A_t$ to make the the purpose of each tokens clear. When the elements of $K$ are elevated to level $j+1$, after removing the tokens for reassignment costs, the algorithm carries at least $999$ newly added tokens for each element in $K$. For each $e\in K$, we put $999$ of these tokens to its previous owner. Similarly, whenever an element $e$ is deleted, we put $999$ tokens to its owner.

Level decreases in Step~2 of \cref{sec:algA} require further token payments. When a set $S\in\mathcal{F}$ owns fewer than $(5/4)^i\cdot c(S)/1000$ elements at level $i$, it have at least $(999\cdot159)\cdot(5/4)^i\cdot c(S)/1000$ tokens put over it: each departure of an owned element puts $999$ tokens to $S$.

We show that $S$ has enough tokens put for the level decreases. For $k\ge0$, let $n_k$ be the number of elements whose levels decrease by exactly $k$. By \cref{inv:upper-bound}, the number of elements whose levels decrease by at least $k$ satisfies $n_k+n_{k+1}+\cdots\le(5/4)^{i-k}c(S)$. The total number of tokens that must be paid is bounded by

\begin{align*}
    \sum_{k=0} 1001k n_k
    &\le 50050 \sum_{k=0} n_k
        + 1001 \sum_{k=51} (k-50)n_k \\
    &= 50050 \sum_{k=0} n_k
        + 1001 \sum_{l=51}\sum_{k=l} n_k \\
    &\le \frac{50050}{1000}(5/4)^i c(S)
        + 1001 \sum_{l=51}(5/4)^{i-l}c(S) \\&\le \frac{50108}{1000}(5/4)^i c(S) 
\end{align*}
The last inequality uses $1001\sum_{l=51}^{\infty}(5/4)^{-l}<58/1000$. Since $50108<999\cdot159$, the tokens put on $S$ suffice for the level decreases in Step~2.\end{proof}

\begin{lemma}\label{lem:manis_total}
    The total number of edges of the bipartite incidence graph ever created during the Step 1 of the algorithm of \cref{sec:algA} is at most $O(Tf \log n)$.
\end{lemma}
\begin{proof}
For each set $S\in\mathcal{F}'_j$, at least $1/5$ of its neighbors in the incidence graph belong to the set $K$ returned by \textsc{MaNIS}. Since each element belongs to at most $f$ sets, the incidence graph has at most $5f|K|$ edges. Every occurrence of an element in $K$ incurs at least one unit of upward level reassignment. Hence, by \cref{lem:tokens_log}, the sum of $|K|$ over the entire execution is $O(T\log n)$.
\end{proof}

\subsection{Parallel Implementation and Proof of \cref{thm:algA}}\label{sec:algA_PRAM}
We prove \cref{thm:algA} by implementing the algorithm of \cref{sec:algA} and analyzing its work and depth.

\algA*

Throughout the execution, we maintain the following data structures:
\begin{itemize}
    \item For each set $S$ and level $i$, a hash table $\textsc{Adj}(S,i)$ containing the active elements of $S$ at levels at most $i$. Thus, $\textsc{Adj}(S,i)=S\cap(E_0\cup\cdots\cup E_i)$.
    \item For each set $S$ and level $i$, a hash table $\textsc{Own}(S,i)$ containing the elements at level $i$ owned by $S$. Thus, $\textsc{Own}(S,i)=\{e\mid \textsc{Owner}(e)=S,\ e\in E_i\}$.
    \item For each element $e$, an array $\textsc{Cont}(e)=\{S\in\mathcal{F}\mid e\in S\}$ containing all sets that contain $e$.
\end{itemize}

We maintain $\textsc{Adj}(S,i)$ only for the $O(\log n)$ levels $i$ satisfying $c(S)\cdot(5/4)^i\in[10^{-6},10^6n]$. The reason why this is enough will be clear in the later description of the algorithm. No analogous restriction is needed for $\textsc{Own}(S,i)$, which we maintain at every level where it is needed. Pointers to the $\textsc{Adj}$ and $\textsc{Own}$ tables are stored in hash maps, and the tables are initialized on demand. Hence no separate initializations are necessary.

While processing an update, we also maintain a hash table $\textsc{Unowned}(i)$ containing the elements at level $i$ that is currently unowned. Pointers to these tables are stored in a hash map, and each table is initialized on demand in $O(1)$ work.

Before the sweep, we perform three tasks. First, for each inserted element $e$, we find a minimum-cost set containing it by searching $\textsc{Cont}(e)$ in parallel. This requires $O(f)$ work, since $|\textsc{Cont}(e)|\le f$. Second, we update the data structures above, making $O(f\log n)$ changes per inserted or deleted element.  Third, after deletions, we check whether the size of any affected table $\textsc{Own}(S,i)$ has fallen below the threshold in \cref{inv:ownership}. If so, we move its contents to $\textsc{Unowned}(i)$. The first two tasks require $O(f\log n)$ expected work per inserted or deleted element and $O(\log(mn))$ depth. For the third task, the ownership threshold can be violated only after at least a $159/160$ fraction of the previously owned elements have left. We amortize the cost of moving the remaining elements over these departures.

We describe how to process a single level $j$ in parallel. The full sweep executes this procedure sequentially for $j=k,k-1,\ldots,0$, where $k=\Theta(\log(Cn))$.

\paragraph{Implementation of Step 1} 
Let $\mathcal{F}'_j$ be the family of sets that violate \cref{inv:upper-bound} at level $j$. Every $S\in\mathcal{F}'_j$ satisfies

\[
|S \cap (E_{0} \cup \cdots \cup E_{j})|
      \in ((5/4)^j \cdot c(S), (5/4)^{j+1} \cdot c(S)].
      \]

Consequently, $c(S)\cdot(5/4)^j\in[10^{-6},10^6n]$, so the required table $\textsc{Adj}(S,j)$ is maintained. 

A set can enter $\mathcal{F}'_j$ only because an element was inserted or because Step~2 moved an element down to level $j$. Insertions can be tracked during the initial updates to the data structures using $O(f\log n)$ work per inserted element. Downward movements can be tracked when elements move from $\textsc{Unowned}(j+1)$ to $\textsc{Unowned}(j)$; we account for this work in the analysis of Step~2. Thus, by maintaining $\mathcal{F}'_j$ in a hash table, we can identify its members without additional work beyond these updates.

Using the hash-table listing operation, we obtain an array of the sets in $\mathcal{F}'_j$ and, for each such set $S$, an array containing $\textsc{Adj}(S,j)$. This gives the input representation required by \cref{lem:manis}. Constructing the representation requires work proportional to the number of vertices and edges in the incidence graph. Since $\textsc{Adj}(S,j)$ is nonempty for every $S\in\mathcal{F}'_j$, the total number of vertices is at most the number of edges. By \cref{lem:manis}, the \textsc{MaNIS} computation requires $O(|E|)$ expected work. By \cref{lem:manis_total}, the total number of incidence edges over all invocations is $O(Tf\log n)$. Thus, constructing the incidence graphs and running \textsc{MaNIS} requires $O(Tf\log n)$ expected total work, or $O(f\log n)$ expected amortized work per inserted or deleted element. The depth is dominated by \textsc{MaNIS}, which requires $O(\log^2(mn))$ worst-case depth w.h.p.


We then move every element in $K$ to level $j+1$ and assign its new owner as specified by the \textsc{MaNIS} output. This move will strictly increase the level of elements in $K$. Suppose an element $e$ moves from level $i$ to level $j+1$. For each $S\in\textsc{Cont}(e)$, we remove $e$ from the maintained tables among $\textsc{Adj}(S,i),\textsc{Adj}(S,i+1),\ldots,\textsc{Adj}(S,j)$. We also remove it from its previous owner's $\textsc{Own}$ table or $\textsc{Unowned}$ table at level $i$ and insert it into its new owner's table at level $j+1$. These changes require $O((j+1-i)f)$ hash table updates. By \cref{lem:tokens_log}, the sum of the upward movement distances is $O(T\log n)$, so there are $O(Tf\log n)$ such updates in total. This gives $O(f\log n)$ amortized work per inserted or deleted element and $O(\log(mn))$ depth.

Whenever elements leave their previous owner, we check whether the number of owned elements has fallen below the threshold in \cref{inv:ownership}. If so, we move its remaining elements to $\textsc{Unowned}(i)$. As before, the threshold can be violated only after at least a $159/160$ fraction of the previously owned elements have left, so we amortize this work over those departures.

\paragraph{Implementation of Step 2} We use the listing operation to collect the contents of $\textsc{Unowned}(j)$ into an array. For each listed element $e$, if $l_{\mathrm{init}}(e)=j$, we assign $e$ to a minimum-cost set containing it. Otherwise, we move $e$ to $\textsc{Unowned}(j-1)$. This requires $O(|\textsc{Unowned}(j)|)$ work and $O(\log(mn))$ depth.

For an element moved to $\textsc{Unowned}(j-1)$, we account for the work using \cref{lem:tokens_log}. For an element reassigned at its initialization level, we charge the work to its earlier insertion into $\textsc{Unowned}$, which is in turn charged to departures from its previous owner. The first case also accounts for the work needed to identify the violating sets for Step~1.

\begin{proof}[Proof of \cref{thm:algA}]
The work and depth bounds follow from the preceding analysis, and the approximation guarantee follows from \cref{thm:approx_correct1}. The algorithm also works when each batch is chosen as a function of the update and output histories of the preceding batches, for the following reasons:
\begin{itemize}
    \item All outputs of the hash table are deterministic, except for the order of elements returned by the listing operation. Our shuffling step makes this order independent of the hash table's internal randomness.
    \item The only nondeterminism in the outputs of the hash tables is the order in which elements are listed. We use these lists only to iterate over all stored elements, and our analysis is independent of their order.
    \item Each invocation of the \textsc{MaNIS} subroutine uses fresh randomness, independent of the preceding execution history.
\end{itemize}

\end{proof}
\subsection{Distributed Implementation and Proof of \cref{thm:algAD}}
We prove \cref{thm:algAD} by showing that the implementation in \cref{sec:algA_PRAM} admits a direct simulation in the \textsf{CONGEST} model.

\algAD*

Each set processor maintains its tables $\textsc{Adj}(S,i)$ and $\textsc{Own}(S,i)$, and each element processor maintains $\textsc{Cont}(e)$. As before, $\textsc{Adj}(S,i)$ is maintained for only $O(\log n)$ levels. Each element also maintains its level and a flag $\textsc{Unowned}(e)$ indicating whether it is currently unowned. This flag corresponds to membership in one of the tables $\textsc{Unowned}(i)$ in the parallel implementation.

When an element is inserted or deleted, it notifies every set containing it, and those sets update their local data structures. If a deletion decreases the size of $\textsc{Own}(S,i)$, then $S$ notifies its remaining owned elements at that level to set $\textsc{Unowned}(e)=\textsf{TRUE}$. These operations require $O(1)$ rounds.

We now describe how to process a level $j$ in $O(\log(mn))$ rounds. A set can belong to $\mathcal{F}'_j$ only if it contains a newly inserted element or an unowned element whose level decreased to $j$ in Step~2. In either case, the element notifies every set containing it to check whether \cref{inv:upper-bound} is violated. This requires $O(1)$ rounds and no additional work compared with the parallel implementation.
We can therefore identify all sets $S\in\mathcal{F}'_j$ and use their tables $\textsc{Adj}(S,j)$ to run the distributed \textsc{MaNIS} algorithm of \cref{lem:manis-congest} on the corresponding bipartite graph. This requires $O(\log(nm))$ rounds. We then move all elements in $K$ to level $j+1$ and assign their owners according to the \textsc{MaNIS} output. Each element $e\in K$ notifies all sets containing it of its new level and owner. If these changes violate \cref{inv:ownership}, the affected set notifies its remaining owned elements at the affected level to mark themselves unowned, as in the deletion procedure. These updates require $O(1)$ rounds. Step~2 can also be implemented in $O(1)$ rounds.
\begin{proof}[Proof of \cref{thm:algAD}]
We allocate $O(\log(mn))$ prescribed rounds to each \textsc{MaNIS} invocation and process the $O(\log(Cn))$ levels sequentially. A union bound over these invocations shows that they all terminate within the phase with high probability. Conditioned on this event, the distributed execution simulates the algorithm of \cref{sec:algA}, so the approximation guarantee follows from \cref{thm:approx_correct1}. The phase therefore uses $R=\Theta(\log(Cn)\log(mn))$ rounds. The communication and computation bounds and robustness to such adaptively chosen batches follow from the same accounting as in the proof of \cref{thm:algA}, since each invocation uses fresh randomness after its input has been fixed.
\end{proof}

\section*{Acknowledgments}
The authors designed and analyzed the algorithms and wrote this paper. ChatGPT 5.6 Sol and Claude Opus 5 were used to review the write-up and assist with copyediting. ChatGPT 5.6 Sol was additionally used to tune the constants yielding the constant-improved approximation factor reported in Appendix~\ref{app:parameter-tuning}, and the authors have verified the details.

\bibliographystyle{alpha}
\bibliography{library}

\appendix
\section{Parameter Tuning}\label{app:parameter-tuning}

The constants in the main presentation were chosen to leave generous slack in the ownership and token invariants. In this appendix, we record a direct reparameterization that improves the approximation factor without changing the algorithmic framework.

\begin{remark}
The parallel and distributed algorithms can be parameterized to maintain a $50H_n$-approximate set cover, and hence a $50(1+\ln n)$-approximate set cover, with the same asymptotic work, depth, round, communication, and computation guarantees.
\end{remark}

\begin{proof}
We use the general ranked $(\epsilon,\delta)$-\textsc{MaNIS} algorithm of Blelloch et al.~\cite{10.1145/1989493.1989497} with
\[
    \epsilon=\frac15
    \qquad\text{and}\qquad
    \delta=\frac5{24}.
\]
Under these parameters, every unselected vertex retains at most a $1-\epsilon=4/5$ fraction of its neighbors, while every selected vertex is assigned at least
\[
    1-\epsilon-\delta=\frac{71}{120}
\]
of its original neighbors. Since $\epsilon$ and $\delta$ are fixed constants, this change affects the complexity of \textsc{MaNIS} only by constant factors.

We retain the geometric level base $5/4$ and replace the ownership invariant by
\[
 \left|\{e\in E_i:\textsc{Owner}(e)=S\}\right|
 \in
 \{0\}\cup
 \left[
     \frac{(5/4)^i c(S)}{50},
     \infty
 \right).
\]
We also redefine the initialization level as
\[
 l_{\mathrm{init}}(e)
 =
 \left\lfloor
 \frac{\log 50-\log c(S')}{\log(5/4)}
 \right\rfloor,
\]
where $S'$ is a minimum-cost set containing $e$.

The upper-bound invariant is restored exactly as in the main analysis. An unselected violating set retains at most
\[
 \frac45(5/4)^{j+1}c(S)
 =
 (5/4)^j c(S)
\]
neighbors in levels at most $j$.

We next verify the ownership slack needed by the movement analysis. For a set $S$ and level $i$, write
\[
    \theta_i=\frac{(5/4)^i c(S)}{50}.
\]
If $S$ is selected while processing level $i-1$, it receives more than
\[
 \frac{71}{120}(5/4)^{i-1}c(S)
 =
 \frac{71}{3}\theta_i
\]
elements at level $i$. Thus, before this ownership group becomes underfull, more than
\[
 \left(\frac{71}{3}-1\right)\theta_i
 =
 \frac{68}{3}\theta_i
\]
of its elements must depart.

We keep the token multiplier from the main analysis equal to $1000$. Each departure therefore leaves $999$ tokens with $S$, so the ownership group accumulates more than
\[
 999\cdot\frac{68}{3}\theta_i
 =
 22644\theta_i
\]
tokens before becoming underfull.

Let $n_k$ denote the number of remaining elements whose levels subsequently decrease by exactly $k$. For every $\ell\ge1$, the upper-bound invariant gives
\[
 \sum_{k\ge\ell}n_k
 \le
 \min\left\{
     \theta_i,
     50\theta_i\left(\frac45\right)^\ell
 \right\}.
\]
It follows that
\begin{align*}
 \sum_{k\ge0} k n_k
 &=
 \sum_{\ell\ge1}\sum_{k\ge\ell}n_k\\
 &\le
 \theta_i
 \sum_{\ell\ge1}
 \min\left\{
     1,
     50\left(\frac45\right)^\ell
 \right\}\\
 &=
 \theta_i
 \left(
     17+
     50\sum_{\ell\ge18}\left(\frac45\right)^\ell
 \right)
 <22\theta_i.
\end{align*}
A downward movement of distance $k$ requires $1001k$ tokens under the accounting in the main proof. Hence all downward movements of this ownership group require fewer than
\[
    1001\cdot22\theta_i
    =
    22022\theta_i
\]
tokens. This is smaller than the $22644\theta_i$ tokens accumulated before the group becomes underfull. The movement analysis therefore continues to hold.

Finally, define
\[
    \operatorname{price}(e)
    =
    \frac{50}{(5/4)^{l(e)}}.
\]
Repeating the approximation argument from \cref{thm:approx_correct1} gives
\[
 \operatorname{cost}(\mathcal S)
 \le
 50H_n\operatorname{cost}(\mathrm{OPT})
 \le
 50(1+\ln n)\operatorname{cost}(\mathrm{OPT}).
\]
All remaining parts of the analysis are unchanged.
\end{proof}

\end{document}